\documentclass[reprint,superscriptaddress,amsmath,amssymb,aps,pre,longbibliography,floatfix]{revtex4-2}

\usepackage{graphicx}
\usepackage{hyperref}
\usepackage{cleveref}
\crefname{section}{Sec.}{Secs.}
\crefname{subsection}{Sec.}{Secs.}
\crefname{appendix}{Appendix}{Appendices}
\crefname{figure}{Fig.}{Figs.}
\crefname{table}{Table}{Tables}
\crefname{equation}{Eq.}{Eqs.}

\begin{document}

\title{Constraint counting and rigidity in dense suspensions across friction coefficients}

\author{Naveen Kumar Agrawal}
\affiliation{FLOW, Department of Engineering Mechanics, KTH -- Royal Institute of Technology, SE-10044, Stockholm, Sweden}

\author{Michel Orsi}
\email{michel.orsi@insa-lyon.fr}
\affiliation{INSA Lyon, Université Lyon 1, Université Jean Monnet Saint-Etienne, CNRS, IMP, UMR5223, 69621 Villeurbanne, France}

\author{Martin Trulsson}
\affiliation{Computational Chemistry, Lund University, SE-221 00 Lund, Sweden}
\affiliation{Department of Environment, Land, and Infrastructure Engineering, Politecnico di Torino, 10129, Torino, Italy}

\author{Luca Brandt}
\affiliation{Department of Environment, Land, and Infrastructure Engineering, Politecnico di Torino, 10129, Torino, Italy}

\date{\today}

\begin{abstract}
How does friction change the contact constraints and structures that develop as dense suspensions approach shear jamming? We use two-dimensional simulations with sliding and rolling friction to compare the raw constraint count $C_{\rm net}$ with an independent constraint count obtained from the rank of a global matrix. Rolling-friction networks exhibit substantial redundancy in both flowing states and arrested snapshots: many contact constraints do not add independent restrictions. Extrapolated to the fitted viscosity divergence, the raw constraint count exceeds the nominal isostatic benchmark with rolling friction, while the independent constraint count approaches it in all cases: $4$ without friction and $6$ with friction. Frictional arrested snapshots also approach this benchmark, but frictionless snapshots do not. Rolling friction changes the contact-bearing population as well: in the densest flowing states, about $40\%$ of particles have no contacts at the strongest rolling friction, compared with $12$--$15\%$ for sliding friction and $5\%$ without friction. We extend the $k$-neighbor method to select particles by their number of constraints and compare the resulting $C_{\rm net}$-neighbor clusters with pebble-game (PG) rigid clusters. At the nominal constraint threshold, the two diagnostics exhibit opposite percolation trends across friction cases on the sampled flowing branches; the $C_{\rm net}$-neighbor contrast depends on the threshold. Arrested snapshots show less contrast, but the diagnostics still differ for frictionless disks and one sliding-only case. A common benchmark does not imply common rheology, common microstructure, or a unique spatial criterion for arrest.
\end{abstract}

\maketitle

\section{Introduction}\label{sec:introduction}

Dense suspensions can shear-jam above a packing fraction that depends on the friction between particles \citep{seto2013discontinuous,mari2014shear}. Sliding friction lowers this jamming packing fraction \citep{mari2014shear,lobry2019shear,orsi2025}, and rolling friction lowers it further \citep{singh2020shear,singh2022stress,sharma2026frictional,agrawal2026rolling}. The inclusion of rolling friction is particularly interesting because it offers a simple way to represent some effects of particle roughness or shape \citep{estrada2011identification,dambrosio2023role,dambrosio2025rheology}. Frictional contacts also affect the suspension microstructure and stress \citep{gallier2014rheology,thomas2018microscopic}. In stress-activated friction models, repulsive forces keep particles apart in a lubricated state at low stress, and friction acts when the applied stress pushes particles into contact. At sufficiently high packing fractions, this can produce discontinuous shear thickening (DST) and shear jamming \citep{seto2013discontinuous,mari2014shear,wyart2014discontinuous,morris2020shear}. Shear thickening also occurs in inertial suspensions \citep{trulsson2012transition,lashgari2014laminar,dong2020unifying} and dry grains with force-dependent friction \citep{dumont2025discontinuous}.

To understand how friction changes the approach to jamming, it is useful to ask how contacts restrict particle motion. Maxwell counting compares the number of scalar constraints imposed by contacts with the number of particle degrees of freedom \citep{maxwell1864}. In the linearized constraint description, a network is isostatic when it has no redundant constraints and no nontrivial infinitesimal motions that preserve them. For disks in two dimensions, the nominal isostatic contact number is $Z_{\rm iso}=4$ without friction, $3$ when all contacts resist sliding, and $2$ when all contacts also resist rolling \citep{santos2020granular}. In flowing or marginal packings, some contacts are mobilized \citep{shundyak2007,trulsson2017effect}. Generalized isostaticity accounts for fully mobilized sliding contacts: if $n_m^s$ is the number of fully mobilized sliding contacts per contact-bearing particle, the marginal count becomes $Z_{\rm iso}=3+n_m^s$ \citep{shundyak2007,henkes2010}. Rolling friction adds an additional state, in which sliding is stuck but rolling is mobilized. Constraint-based models have also been used to describe suspension rheology, including a recent approach based on counts of locked and sliding contacts \citep{guy2018,mao2026constraint}. However, contact or constraint counts are not sufficient tests of rigidity: constraints may be redundant and collective motions may persist. Stability depends on geometry and the admissible forces \citep{pellegrino1986matrix,vermeulen2017geometry}. The mean contact number alone neither determines how many constraints are independent nor reveals how the contact constraints are arranged across the network.

The spatial organization of those constraints is a separate question. A mean count can approach its jamming value while constraints are spread unevenly, leaving some regions rigid and others free to move. Cluster analyses look for system-spanning structures in the contact network that may help resist the imposed stress. \citet{goyal2024flow} selected particles by their number of frictional neighbors and found that percolation of four-neighbor clusters correlated with stress spikes in flowing suspensions near DST. Pebble-game analyses instead identify clusters that are rigid in a graph model \citep{jacobs1997,henkes2016,liu2019,vandernaald2024minimally,santra2025rigid,pandare2026contact}; for frictional networks, each contact state is assigned a fixed number of graph constraints \citep{henkes2016,lester2018}. The growth and percolation of these clusters have been linked to the approach to shear jamming \citep{vandernaald2024minimally,santra2025rigid,pandare2026contact,singh2026rigidity}, and the two diagnostics have been compared for sliding-friction suspensions \citep{orsi2026network}. With rolling friction, however, a contact carries one, two, or three constraints depending on its state, so the number of frictional neighbors no longer measures how constrained a particle is. To our knowledge, constraint redundancy and mobilized rolling contacts have not been examined in this context, nor have the two cluster diagnostics been compared for networks with rolling friction.

Here, we study constraint redundancy and spatial organization in two-dimensional, high-stress simulations spanning five pairs of sliding and rolling friction coefficients $(\mu_s,\mu_r)$. Using the rank of the global constraint matrix, we ask whether the independent count approaches a common benchmark at the fitted viscosity divergence for all friction cases. We also measure the fraction of particles without contacts, which are excluded from the counts and become surprisingly numerous with rolling friction. To compare spatial organization, we select clusters by particle constraint count rather than frictional-neighbor count, extending \citet{goyal2024flow}, and adapt the pebble game to rolling constraints. We ask whether the diagnostics identify the same clusters, focusing on flowing states and examining individual arrested snapshots.

\section{Numerical model}\label{sec:model}

We simulate bidisperse disks with radii $a_1=a$ and $a_2=1.4a$ and equal packing fractions, $\phi_1=\phi_2=\phi/2$. The packing fraction uses the geometric radii, without the roughness layer. The simulations are stress-controlled, at fixed packing fraction, in the non-Brownian, inertialess limit, with Lees--Edwards boundary conditions. The square box has side $120a$ and contains approximately $2000$--$3000$ particles over the packing-fraction range studied. The discrete-element method uses pairwise lubrication \citep{jeffrey1984,jeffrey1992}, single-particle Stokes drag, and force and torque balance \citep{orsi2022,orsi2023,orsi2025}:
\begin{align}
    \mathbf0&=\mathbf F_i^{\rm H}+\sum_j(\mathbf F_{ij}^{n}+\mathbf F_{ij}^{t}+\mathbf F_{ij}^{\rm rep})\ ,\\
    \mathbf0&=\mathbf T_i^{\rm H}+\sum_j(\mathbf T_{ij}^{s}+\mathbf T_{ij}^{r})\ .
\end{align}
Here $\mathbf F_{ij}$ is the force on $i$ from $j$; H, $n$, $t$, and rep denote hydrodynamic, normal, tangential, and repulsive contributions, while $s$ and $r$ denote sliding and rolling torques.

An external roughness layer of thickness $h_r=0.005a$ activates contact at a positive surface gap $h_{ij}=|\mathbf R_j-\mathbf R_i|-a_i-a_j<h_r$, without overlap of the particle cores. Here $\mathbf R_i$ is the position of particle $i$; periodic images follow the Lees--Edwards boundaries. Let $\mathbf n_{ij}$ point from $i$ to $j$ and $\delta_n=h_r-h_{ij}$. The Hertzian normal force and tangential stiffness are
\begin{equation}
    \mathbf F_{ij}^{n}=-k_n\delta_n^{3/2}\mathbf n_{ij}\ ,
    \qquad k_t=\frac{2|\mathbf F_{ij}^{n}|}{7\delta_n}\ .
\end{equation}
The normal stiffness is chosen so that the maximum total compression is approximately $1\%$ of the roughness thickness. Sliding and rolling springs accumulate relative motion according to
\begin{align}
    \dot{\boldsymbol\xi}_{ij}^{t}
    &=(\mathbf U_i-\mathbf U_j)_\perp+
    (a_i\boldsymbol\omega_i+a_j\boldsymbol\omega_j)\times\mathbf n_{ij}\ ,\\
    \dot{\boldsymbol\xi}_{ij}^{r}
    &=\tilde a_{ij}(\boldsymbol\omega_i-\boldsymbol\omega_j)\times\mathbf n_{ij}\ ,
    \qquad \tilde a_{ij}=\frac{a_i a_j}{a_i+a_j}\ .
\end{align}
Here $\mathbf U_i$ and $\boldsymbol\omega_i$ are the particle velocity and angular velocity, and the subscript $\perp$ denotes the component perpendicular to $\mathbf n_{ij}$. The sliding force is obtained from the trial force $-k_t\boldsymbol\xi_{ij}^{t}$ capped at $\mu_s|\mathbf F_{ij}^{n}|$; the rolling quasi-force is obtained similarly from $-k_t\boldsymbol\xi_{ij}^{r}$ with cap $\mu_r|\mathbf F_{ij}^{n}|$ \citep{luding2008cohesive,singh2020shear}. The corresponding torques are $\mathbf T_{ij}^{s}=a_i\mathbf n_{ij}\times\mathbf F_{ij}^{t}$, $\mathbf T_{ji}^{s}=a_j\mathbf n_{ij}\times\mathbf F_{ij}^{t}$, and $\mathbf T_{ij}^{r}=\tilde a_{ij}\mathbf n_{ij}\times\mathbf F_{ij}^{r}=-\mathbf T_{ji}^{r}$. Rolling friction acts only while sliding is stuck; a sliding contact carries no rolling friction.

The repulsive force has magnitude $F_0\exp(-h_{ij}/\lambda)$ and range $\lambda=0.05a$, setting the stress scale $\sigma_0=F_0/a$ and shear-rate scale $\dot\gamma_0=\sigma_0/\eta_0$, where $\eta_0$ is the solvent viscosity. Contact and repulsive forces are capped below $h_{ij}/a=10^{-5}$; lubrication and repulsion are truncated above $h_{ij}/a=0.3$. We fix $\tilde\sigma=\sigma/\sigma_0=100$ and consider five friction pairs: $(\mu_s,\mu_r)=(0,0),(0.5,0),(1,0),(1,0.5),(1,1)$. Within each case the coefficients are uniform; for $\mu_s>0$, every contact is frictional. At $\tilde\sigma=100$, the applied stress is much larger than the repulsive stress scale, so the frictional systems lie on the high-stress branch. Flowing runs extend to accumulated strain $\gamma=12$; signals are recorded at equal strain intervals $\Delta\gamma=0.01$, and averages use data at $\gamma\geq2$, after the initial transient. A run is classified as arrested (jammed) when the shear rate remains at or below $10^{-8}$ in simulation units for $100$ consecutive time steps. Arrested data are individual snapshots recorded within the output interval $\Delta\gamma=0.01$; in a finite system, arrest can occur below the fitted viscosity-divergence packing fraction $\phi_m$. For flowing states, we report the relative viscosity $\eta_r=\sigma/(\eta_0\dot\gamma)$, with $\dot\gamma$ the shear rate.

\section{Counting contact constraints}\label{sec:counting}

For each instantaneous contact network, let $N_a$ denote the number of particles with at least one contact. Only zero-contact particles, termed rattlers here, are excluded; no recursive removal of mechanically underconstrained particles is performed \citep{koeze2016mapping}. Their instantaneous fraction is $f_{\rm rattler}=(N-N_a)/N$, where $N$ is the total number of particles. Flowing-state values are strain averages $\langle f_{\rm rattler}\rangle_\gamma$, with $\langle\cdot\rangle_\gamma$ denoting an average over sampled strains $\gamma\geq2$. Let $N_c$ be the number of unique contacts. The mean contact number is $Z=2N_c/N_a$, where the factor of two counts each contact once for each of its two particles. We count one scalar constraint for each normal contact, one additional constraint when sliding is stuck, and a third when rolling is also stuck:
\begin{equation}\label{eq:contact_count}
    c_{ij}=
    \begin{cases}
    1\ ,&\text{frictionless or sliding mobilized},\\
    2\ ,&\text{sliding stuck, rolling free or mobilized},\\
    3\ ,&\text{sliding and rolling stuck}.
    \end{cases}
\end{equation}
These $c_{ij}$ are constraints in the instantaneous rigid-contact idealization of the stiff-particle model. Each particle has $d_f$ degrees of freedom: $d_f=2$ for frictionless disks (two translations) and $d_f=3$ otherwise (two translations and one rotation). So the network has $D=N_a d_f$ degrees of freedom. Let $M=\sum_{\langle ij\rangle}c_{ij}$ count the constraints, with each contact included once. The particlewise and mean constraint counts are
\begin{equation}\label{eq:cnet}
    C_{{\rm net},i}=\sum_j c_{ij}\ ,\qquad
    C_{\rm net}=\frac{2M}{N_a}\ .
\end{equation}
We call $C_{\rm net}$ the raw constraint count. Equivalently, $C_{\rm net}=Z+Z_s+Z_r$, where $Z_s$ and $Z_r$ count contacts stuck in sliding and rolling, respectively, defined like $Z$. For sliding-only systems, $C_{\rm net}=2Z-2n_m^s$; with rolling friction, $C_{\rm net}=3Z-4n_m^s-2n_m^r$, where $n_m^s$ and $n_m^r$ are the numbers of sliding-mobilized contacts and of contacts with sliding stuck and rolling mobilized, per contact-bearing particle. Maxwell's condition $M=D$ gives $C_{\rm net}=2d_f$. For frictional disks, this recovers $Z=3+n_m^s$ \citep{shundyak2007} for sliding friction and extends it to $Z=2+\tfrac{4}{3}n_m^s+\tfrac{2}{3}n_m^r$ with rolling friction. These conditions assume independent constraints; we therefore also account for redundancy.

The global constraint matrix $\mathsf R$ maps particle translations and, for frictional disks, rotations to the active relative contact motions. Its $M$ rows and $D$ columns are described in \mbox{\cref{app:rank}}. In terms of its rank $r=\operatorname{rank}\mathsf R$, the independent count is
\begin{equation}\label{eq:cind}
    C_{\rm ind}=\frac{2r}{N_a}\ ,\qquad
    C_{\rm net}-C_{\rm ind}=\frac{2(M-r)}{N_a}\ .
\end{equation}
We call $C_{\rm ind}$ the independent constraint count. These definitions apply to instantaneous networks; flowing results are strain averages, while arrested results are individual snapshots. The difference $C_{\rm net}-C_{\rm ind}$ measures redundant rows.

Consider three disks in a closed loop, with every contact stuck in sliding and rolling. A stuck rolling contact imposes equal infinitesimal rotations. Equality at contacts $1$--$2$ and $2$--$3$ already implies equality at $3$--$1$: the third rolling constraint increases $M$ but not the rank. This conceptual example is not an identified loop in the data. Dependencies can involve different constraint types, so a redundant row need not be uniquely attributable to a contact or motion.

Since the rank of $\mathsf R$ cannot exceed its number of columns, $r\leq D$, and
\begin{equation}\label{eq:rank_bound}
    C_{\rm ind}\leq 2d_f\ .
\end{equation}
Uniform translations in the periodic cell lower the maximum rank, giving a small finite-size correction (\cref{app:rank}). At maximum rank, no nontrivial infinitesimal motion remains in the constraint model. Neglecting the correction, we call $2d_f$ the nominal isostatic benchmark: it bounds $C_{\rm ind}$, but not $C_{\rm net}$. Maximum rank does not establish isostaticity: there must also be no redundant constraints, $C_{\rm net}=C_{\rm ind}$. Neither count alone demonstrates that a unilateral frictional network supports the imposed shear stress without rearrangement.

\section{Results}\label{sec:results}

\subsection{Viscosity and fitted divergence}\label{subsec:rheology}

\begin{figure}[!b]
    \centering
    \includegraphics[width=\linewidth]{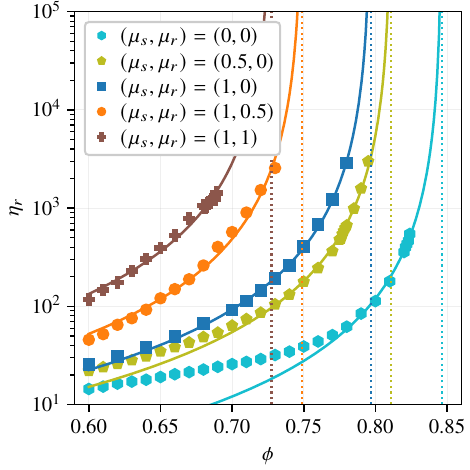}
    \caption{Relative viscosity versus packing fraction. Solid lines are Maron--Pierce fits; dotted vertical lines mark $\phi_m$ values. In legend order, the fitted values are $\phi_m=0.85$, $0.81$, $0.80$, $0.75$, $0.73$. Fit uncertainties and prefactors: \cref{tab:mp_fit_params}.}
    \label{f:eta_vs_phi}
\end{figure}

\cref{f:eta_vs_phi} shows $\eta_r(\phi)$ for the five friction cases. We fit the dense flowing data with the Maron--Pierce form \citep{maron1956,morris2020shear},
\begin{equation}\label{eq:mp}
    \eta_r=\alpha(1-\phi/\phi_m)^{-2}\ .
\end{equation}
The fitted viscosity diverges at $\phi_m$. Consistent with earlier work, $\phi_m$ decreases with sliding friction and decreases further with rolling friction \citep{singh2020shear,sharma2026frictional,agrawal2026rolling}. The fitted values are given in the caption of \cref{f:eta_vs_phi}; complete fit parameters and sampled states are listed in \cref{tab:mp_fit_params} in \cref{app:states}.

We use $\phi_m$ as an extrapolated reference, not a sharp jamming point: finite-time arrest is statistical and can occur below $\phi_m$. The coordinate $\Delta\phi=\phi-\phi_m$ allows comparison between cases; extrapolations to $\Delta\phi=0$ do not describe observed jammed states.

\begin{figure*}[!t]
    \centering
    \includegraphics[width=\linewidth]{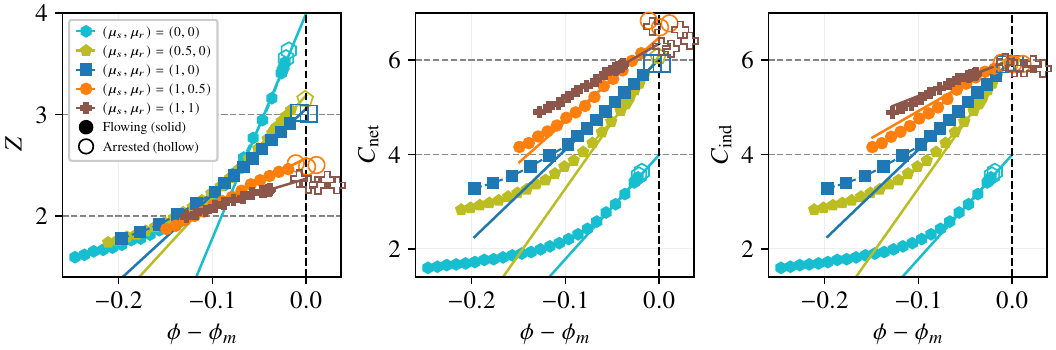}
    \caption{Network observables versus $\Delta\phi=\phi-\phi_m$: (left) mean contact number $Z$, (middle) raw constraint count $C_{\rm net}$, and (right) independent constraint count $C_{\rm ind}$. Solid symbols are flowing strain averages; hollow symbols are individual arrested snapshots. Solid colored lines are linear fits to the flowing data extrapolated to $\Delta\phi=0$, marked by the vertical dashed line. Horizontal dashed lines mark $Z=3$ and $2$, the nominal isostatic values if all contacts are stuck in sliding and if all are stuck in both sliding and rolling, respectively (left), and $2d_f=4$ and $6$ (middle, right).}
    \label{f:znet_components_vs_gap}
\end{figure*}

\subsection{Contact counts, redundancy, and extrapolation}\label{subsec:constraint}

The mean contact number increases toward the dense end of each flowing branch [\cref{f:znet_components_vs_gap}, left]. Linear extrapolation to $\Delta\phi=0$ gives the intercepts $Z_c=4.00\pm0.02,3.19\pm0.01,3.06\pm0.01,2.57\pm0.01,$ and $2.37\pm0.01$ in the order of coefficient pairs in \cref{f:eta_vs_phi}. Their progression toward lower values with increasing friction is consistent with more components of relative motion being resisted.

The corresponding raw and independent intercepts are $C_{{\rm net},c}=4.00\pm0.02$, $6.10\pm0.02$, $6.01\pm0.01$, $6.48\pm0.03$, and $6.35\pm0.01$ [\cref{f:znet_components_vs_gap}, middle] and $C_{{\rm ind},c}=4.00\pm0.02$, $6.10\pm0.02$, $6.01\pm0.01$, $6.06\pm0.03$, and $6.02\pm0.02$ [\cref{f:znet_components_vs_gap}, right]. For every snapshot, the independent count $C_{\rm ind}$ cannot exceed $2d_f$, by \cref{eq:rank_bound}; its fitted intercepts above $6$ are therefore extrapolation overshoots. The raw count $C_{\rm net}$ has no such bound. For frictionless networks $C_{\rm net}=Z$ snapshot by snapshot. Comparing the two counts shows where constraints are redundant. Without rolling friction, $C_{\rm net}$ and $C_{\rm ind}$ are nearly equal [\cref{f:znet_components_vs_gap}, middle and right], so few constraints are redundant. This is an empirical result; normal and sliding constraints can also be redundant in principle. With rolling friction, $C_{{\rm net},c}$ exceeds $6$ appreciably while $C_{{\rm ind},c}$ lies much closer to it. The separation of $C_{\rm net}$ and $C_{\rm ind}$ in the sampled networks shows that many rows of the constraint matrix are redundant. For $(\mu_s,\mu_r)=(1,0.5)$, $C_{\rm net}$ reaches $2d_f$ while $C_{\rm ind}$ remains below it. Stronger rolling friction can reduce the contact number without proportionally reducing the raw constraint count.

The global rank counts only independent constraints. Unlike the raw count, the extrapolated $C_{{\rm ind},c}$ lies within $2\%$ of $2d_f$ in all friction cases, without interpolating between the frictionless and frictional limits. Individual arrested snapshots of the frictional cases also have $C_{\rm ind}\simeq2d_f$, while with rolling friction $C_{\rm net}$ remains well above $2d_f$ (\cref{f:znet_components_vs_gap}, hollow symbols). Frictionless arrested snapshots instead lie below the benchmark, at $C_{\rm ind}\simeq3.6$; the origin of this discrepancy is unclear and requires further investigation. Structural ordering can arise in frictionless disk packings \citep{koeze2016mapping}, but its possible role here has not been assessed. The approach to $2d_f$ makes $C_{\rm ind}$ a useful comparative measure, but does not by itself establish isostaticity or a jamming criterion. The quoted errors describe the individual fits; they do not include sensitivity to the fitting interval or uncertainty in $\phi_m$. The rolling-stuck and mobilized-contact counts are shown in \cref{f:contact_states} in \cref{app:states}; they satisfy the identities of \cref{sec:counting}.

\begin{figure}[!t]
    \centering
    \includegraphics[width=\linewidth]{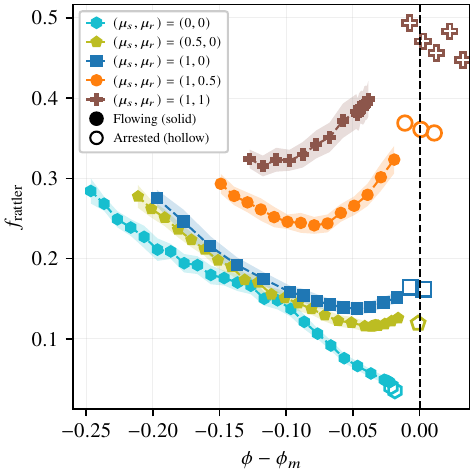}
    \caption{Fraction of zero-contact particles versus $\Delta\phi=\phi-\phi_m$. Solid symbols are flowing strain averages, with shaded bands showing one standard deviation over sampled strains; hollow symbols are individual arrested snapshots. The vertical dashed line marks $\Delta\phi=0$. Zero-contact particles are excluded from $N_a$; particles with contacts may also be mechanically underconstrained.}
    \label{f:rattlers_2d}
\end{figure}

The zero-contact fraction provides a complementary microstructural measure (\cref{f:rattlers_2d}). In both rolling friction cases it turns upward toward $\phi_m$, reaching approximately $32\%$ for $\mu_r=0.5$ and $40\%$ for $\mu_r=1$ in the densest sampled flowing states, compared with about $12$--$15\%$ for sliding friction and $5\%$ without friction. A modest upturn near $\phi_m$ also appears for sliding friction, so the trend is not exclusive to rolling friction. An increase in rattlers with rolling friction has also been reported by \citet{sharma2026frictional}, where rattlers are defined as particles without frictional contacts. The high zero-contact fraction points to a sparser contact network, in which fewer particles carry contacts. Because $Z$ is normalized by contact-bearing particles, excluding rattlers, the lower $Z$ at higher friction [\cref{f:znet_components_vs_gap}, left] shows that contact-bearing particles also have fewer contacts on average. Rolling friction allows a contact to carry more constraints, consistent with a lower contact number and more rattlers. These observations do not establish a causal link between the two. In arrested snapshots the zero-contact fraction remains large with rolling friction, about $36\%$ for $\mu_r=0.5$ and $45$--$50\%$ for $\mu_r=1$.

\begin{figure}[!t]
    \centering
    \includegraphics[width=\linewidth]{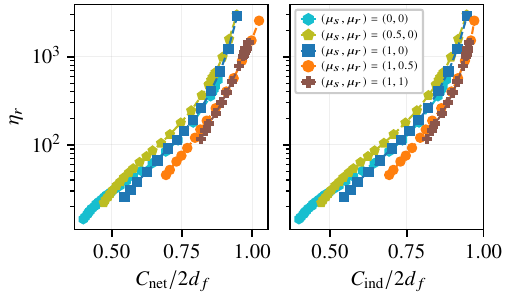}
    \caption{Relative viscosity versus (left) the raw constraint count $C_{\rm net}$ and (right) the independent constraint count $C_{\rm ind}$, both scaled by the nominal isostatic benchmark $2d_f$ ($4$ without friction, $6$ otherwise). Frictionless and sliding-only curves fall close together; rolling curves lie at larger scaled counts.}
    \label{f:eta_counts}
\end{figure}

\cref{f:eta_counts} shows the viscosity against the constraint counts scaled by the nominal isostatic benchmark $2d_f$. With this scaling, the frictionless and sliding-only curves fall close together, consistent with the collapse reported for sliding friction using a related constraint ratio \citep{mao2026constraint}. The rolling curves do not join them: at the same viscosity they have larger scaled constraint counts. Near the dense end, the raw constraint count for $(\mu_s,\mu_r)=(1,0.5)$ exceeds the benchmark, $C_{\rm net}/2d_f>1$, whereas $C_{\rm ind}/2d_f$ stays below one, as required by \cref{eq:rank_bound}. Scaling by the benchmark therefore brings the non-rolling cases together, but not the rolling cases. Although the extrapolated $C_{\rm ind}$ approaches the same benchmark, the relation between viscosity and constraint count depends on rolling friction. Related simulations find different particle kinematics across rolling-friction cases, even when rheology nearly collapses at matched distance from jamming \citep{agrawal2026rolling}.

\subsection{Spatial organization and percolation}\label{subsec:realspace}

We compare two cluster diagnostics on the same instantaneous networks. First, following the $k$-neighbor approach of \citet{goyal2024flow}, we select particles with $C_{{\rm net},i}\geq2d_f$ ($4$ frictionless, $6$ frictional) and connect contacting selected particles. We call these $C_{\rm net}$-neighbor clusters. The selection is performed once on the original contact network, not by recursive pruning as in $k$-core analysis \citep{sedes2022core}. We use $C_{\rm net}$ rather than $C_{\rm ind}$ because the global rank is a property of the whole network: whether a constraint is independent depends on all the others, so independent constraints cannot be assigned uniquely to individual particles. Clusters contain at least two particles; isolated selected particles are not counted. The criterion counts the active scalar constraints in \cref{eq:contact_count}, rather than simply the number of frictional neighbors as in \citet{goyal2024flow}. A contact to an unselected neighbor contributes to $C_{{\rm net},i}$ but is not an edge of the selected cluster. Thus even a high local count does not guarantee that the selected subgraph is rigid.

Second, for frictional networks we identify rigid clusters using the $(3,3)$ pebble game (PG) of \citet{henkes2016}, which we adapt to rolling constraints. A contact is represented by one, two, or three parallel graph edges according to \cref{eq:contact_count}. For frictionless disks, where individual rotations do not enter the constraints, we use the $(2,3)$ central-force game \citep{jacobs1997,henkes2016}. In the $(2,3)$ game even a single contact forms a rigid two-particle cluster, and different clusters can share a hinge particle.

The pebble game tests a generic graph model, not the geometry-dependent rank of $\mathsf R$ \citep{lester2018,liu2019}. In particular, the frictional $(3,3)$ body--bar representation does not enforce the special kinematics of disk contacts: normal constraints do not restrict spins, and sticking networks can retain collective spin modes. The graph also omits periodic-image labels needed for a fixed-cell periodic rigidity test \citep{ross2014periodic}. We therefore call them PG rigid clusters: like the rigid clusters of earlier suspension studies \citep{santra2025rigid,orsi2026network}, they are rigid in a degrees-of-freedom count and need not be rigid under the actual contact kinematics. For the clusters included in the analysis, we retain particles in contact with nonrigid neighbors, unlike the interior-particle selection used in earlier studies \citep{pandare2026contact,orsi2026network}.

\begin{figure*}[!t]
    \centering
    \includegraphics[width=\linewidth]{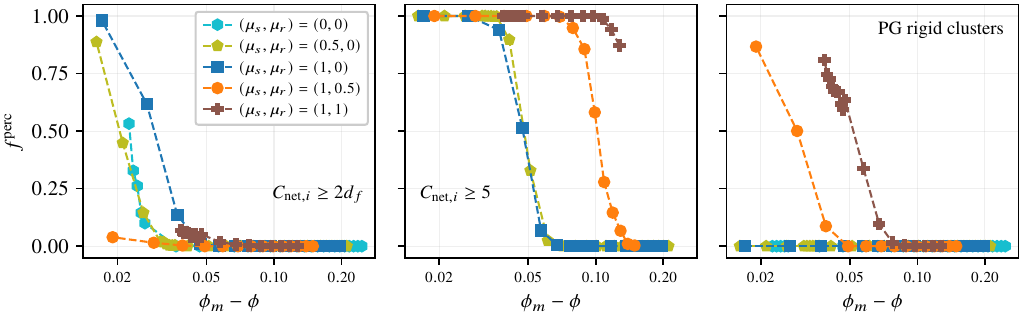}
    \caption{Fraction of sampled strains with a percolating cluster versus the positive gap $\phi_m-\phi=-\Delta\phi$ (logarithmic horizontal axes). $C_{\rm net}$-neighbor clusters are selected using (left) the nominal threshold $C_{{\rm net},i}\geq2d_f$ and (middle) the common threshold $C_{{\rm net},i}\geq5$. The right panel shows PG rigid clusters. The superscript ``perc'' distinguishes these fractions from particle membership fractions. All points describe flowing states.}
    \label{f:fperc_gap}
\end{figure*}

In both approaches, a cluster is counted as percolating when it spans the periodic cell in both flow and gradient directions. $I_{\rm perc}(\gamma)=1$ if at least one cluster percolates and $0$ otherwise. The reported fraction is
\begin{equation}\label{eq:fperc}
    f^{\rm perc}=\langle I_{\rm perc}(\gamma)\rangle_\gamma\ .
\end{equation}
We denote this fraction by $f^{\rm perc}_{C_{\rm net}^{\rm neigh}}$ for $C_{\rm net}$-neighbor clusters and $f^{\rm perc}_{\rm rig}$ for PG rigid clusters. It is a fraction of sampled strains, not a time-weighted arrest probability; successive samples may be correlated. Periodic wrapping is assessed separately from cluster extraction, accounting for the Lees--Edwards boundaries.

For frictionless and sliding-only contacts, the $C_{\rm net}$-neighbor clusters begin percolating within approximately $\phi_m-\phi\lesssim0.04$ and reach $f^{\rm perc}_{C_{\rm net}^{\rm neigh}}\simeq0.5$--$1$ in the densest flowing states [\cref{f:fperc_gap}, left]. With rolling friction, their percolation fraction remains below approximately $0.1$. Thus, selecting particles above the respective nominal benchmarks does not select equivalent percolating structures across friction cases.

The pebble-game result shows the opposite contrast [\cref{f:fperc_gap}, right]: rolling cases reach $f^{\rm perc}_{\rm rig}\simeq0.8$--$0.9$ near the dense end of the flowing branch, whereas no percolating PG rigid cluster is detected in the sampled frictionless or sliding-only states. The latter observations concern this data set and sampled range, not the impossibility of rigidity percolation in those systems \citep{henkes2016,santra2025rigid}. Instantaneous percolation also does not imply sustained arrest: contact breaking or mobilization can renew a cluster; its ability to block the imposed shear also depends on geometry, boundary conditions, and force admissibility \citep{vermeulen2017geometry,orsi2026network}. In arrested snapshots the contrast is reduced, but the diagnostics still differ for frictionless disks and for $(\mu_s,\mu_r)=(1,0)$ (\cref{f:arrested_clusters} in \cref{app:arrested}). Percolation does not reveal cluster membership or location.

\begin{figure*}[!t]
    \centering
    \includegraphics[width=\linewidth]{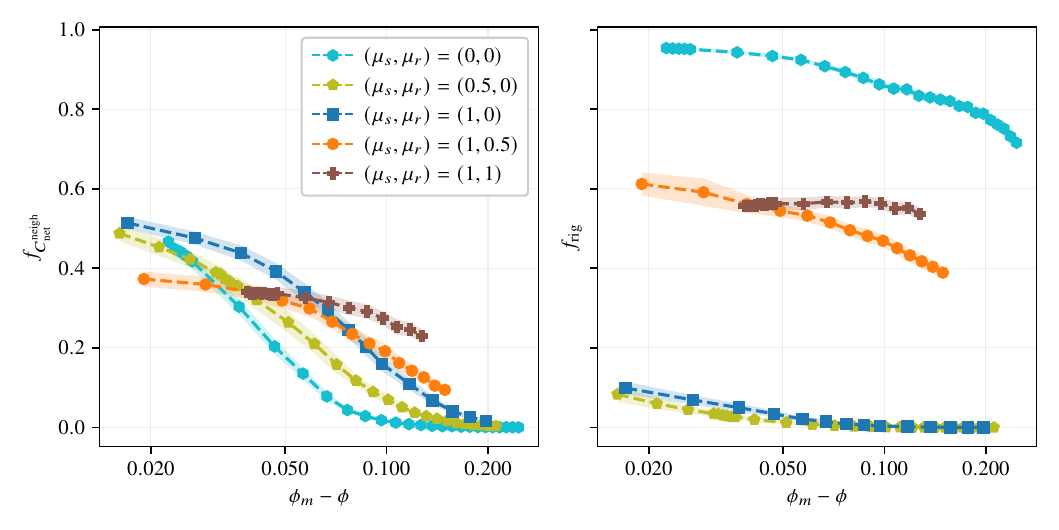}
    \caption{Particle membership versus the positive gap $\phi_m-\phi$ (logarithmic horizontal axes). Left: fraction $f_{C_{\rm net}^{\rm neigh}}$ of particles in $C_{\rm net}$-neighbor clusters, $C_{{\rm net},i}\geq4$ for frictionless disks and $\geq6$ otherwise. Right: fraction $f_{\rm rig}$ in PG rigid clusters, including particles touching nonrigid neighbors. Fractions are of all $N$ particles. Symbols are strain averages; shaded bands show one standard deviation over sampled strains. Membership in any cluster is distinct from membership in a percolating cluster.}
    \label{f:membership}
\end{figure*}

The membership fraction is the fraction of all particles, including rattlers, that belong to a cluster, $f_{C_{\rm net}^{\rm neigh}}$ or $f_{\rm rig}$; particles shared by clusters are counted once. It reveals a further distinction [\cref{f:membership}]. For sliding-only contacts, many particles belong to $C_{\rm net}$-neighbor clusters near the dense end of the branch (about half), but only a small fraction (about $10\%$) belong to PG rigid clusters. Frictionless disks, by contrast, have a large PG rigid-cluster membership despite the absence of a percolating cluster. In the $(2,3)$ game, a single contact already forms a rigid pair, so every particle with a contact belongs to some PG rigid cluster, resulting in many small clusters, mostly pairs (\cref{f:cluster_size} in \cref{app:clusters}). A large fraction alone is therefore not evidence of extended rigid structures. Rolling cases combine substantial PG rigid-cluster membership with frequent PG rigid-cluster percolation. Their size distributions include system-spanning clusters, while $C_{\rm net}$-neighbor clusters rarely percolate and their size distributions have shorter tails than for sliding-only contacts (\cref{f:cluster_size}). The two constructions therefore measure different things. The threshold measures how many constraints a particle carries; the pebble game tests whether constraints form a rigid group in the graph model. With rolling friction, PG rigid clusters include many particles below the threshold; without rolling friction, many highly constrained particles do not form PG rigid clusters.

\begin{figure*}[t]
    \centering
    \includegraphics[width=\linewidth]{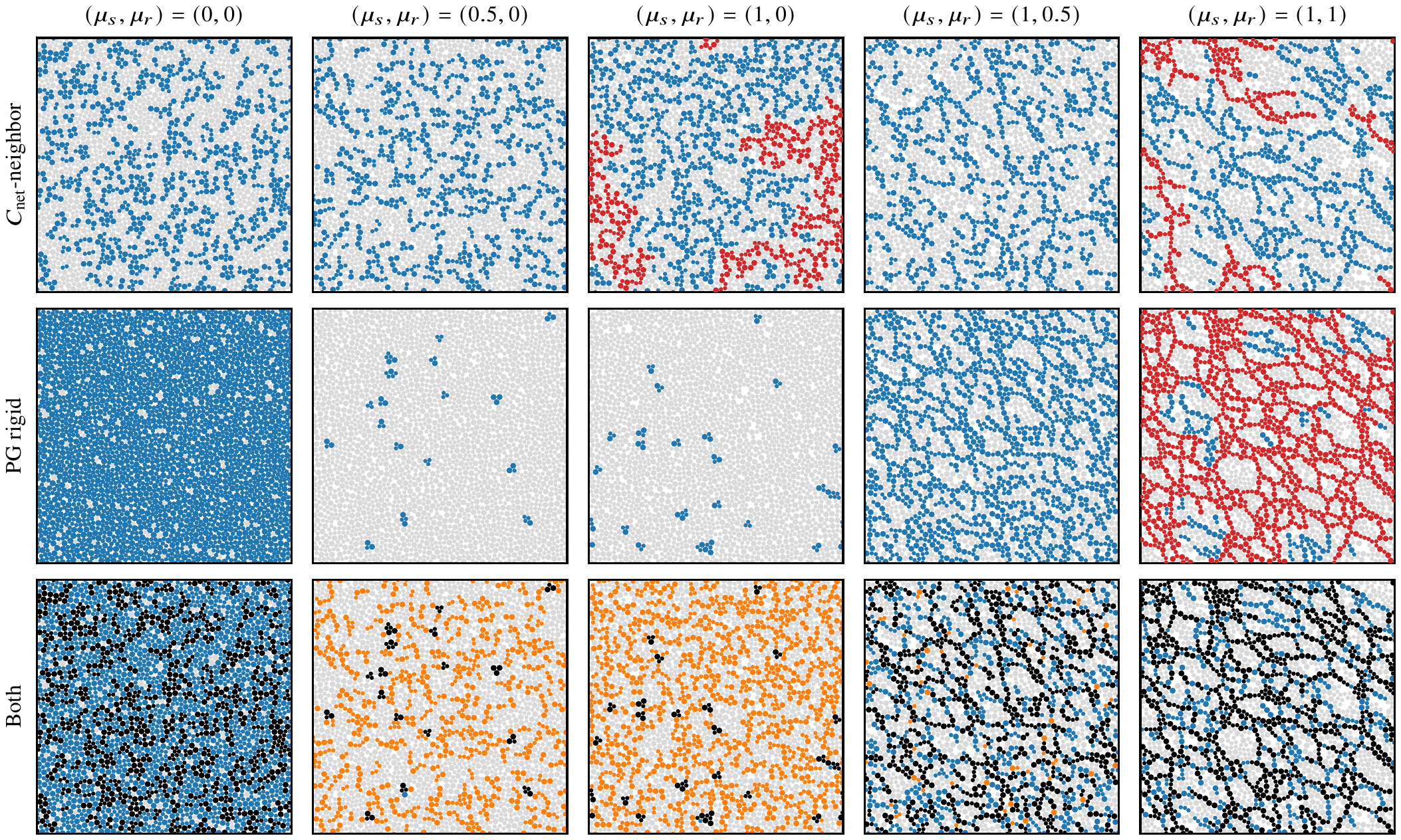}
    \caption{Cluster membership for the five friction cases at $\phi_m-\phi\simeq0.04$. Each column uses the same configuration in all three rows. Top ($C_{\rm net}$-neighbor): $C_{\rm net}$-neighbor clusters, with $C_{{\rm net},i}\geq4$ for frictionless disks and $\geq6$ otherwise. Middle (PG rigid): PG rigid clusters. Both rows show all cluster particles: red denotes particles in a percolating cluster and blue denotes particles in nonpercolating clusters, without distinguishing individual clusters. Bottom (Both): orange, $C_{\rm net}$-neighbor selection only; blue, PG selection only; black, both; gray, neither. In the top and middle rows, gray denotes particles outside the corresponding selection. A percolating cluster in one snapshot, including the top-right example, does not imply a large strain-sampled percolation fraction.}
    \label{f:percolation_map}
\end{figure*}

The maps in \cref{f:percolation_map} compare both diagnostics on the same configurations at $\phi_m-\phi\simeq0.04$. The third row distinguishes their intersection from particles selected by only one. In the sliding-only examples, most $C_{\rm net}$-neighbor particles lie outside PG rigid clusters; the frictionless example shows the converse. Rolling examples contain particles in both selections and in only one. The snapshots illustrate the selections, while \cref{f:fperc_gap} quantifies strain-sampled percolation.

At the common threshold $C_{{\rm net},i}\geq5$, $C_{\rm net}$-neighbor clusters in rolling-friction cases percolate over a wider sampled gap range than in sliding-only cases [\cref{f:fperc_gap}, middle], reversing the contrast at $C_{{\rm net},i}\geq6$. The contrast therefore depends on the threshold, and a common threshold need not represent equivalent isostaticity conditions across friction cases.

\section{Discussion and conclusions}\label{sec:discussion}

Rolling friction changes not only how many constraints contacts carry, but also how many of those constraints are independent. Comparing the raw constraint count with the independent constraint count reveals substantial redundancy in the sampled flowing networks. For $(\mu_s,\mu_r)=(1,0.5)$, the raw count reaches the nominal isostatic benchmark while the independent count is still below it. Redundancy persists in the rolling-friction arrested snapshots, where the raw count is well above the benchmark. Thus, raw counts alone can overstate the restrictions on collective particle motion.

Despite these differences, the independent count extrapolates close to $2d_f$ for all five friction cases, and the frictional arrested snapshots also approach this benchmark. This links otherwise dissimilar networks, but is not a demonstrated jamming criterion. The extrapolations depend on the fits, rank does not establish admissible force balance or sustained arrest, and the sub-benchmark frictionless arrested snapshots remain unexplained.

The same benchmark does not imply the same route toward it. The frictionless and sliding-only viscosities lie close together when plotted against $C_{\rm ind}/2d_f$, but the rolling-friction data do not. The normalized independent count therefore does not collapse the rheology across all friction cases studied. Rolling friction also changes the population used to calculate the count: at the dense end of the flowing branch, up to about $40\%$ of particles have no contacts, compared with $12$--$15\%$ with sliding friction and $5\%$ without friction. In rolling-friction arrested snapshots, the fraction is about $36$--$50\%$. A highly constrained contact-bearing population can thus coexist with many contact-free particles. This contrast is a microstructural finding in its own right; it does not by itself establish what causes the rheological differences.

The spatial diagnostics reveal a further distinction. At the nominal threshold $C_{{\rm net},i}\geq2d_f$, $C_{\rm net}$-neighbor clusters and PG rigid clusters show opposite percolation trends across friction cases in the sampled flowing states. Their disagreement is not a contradiction: the particlewise constraint count includes constraints from contacts to particles outside a selected cluster, whereas the pebble game tests collective rigidity in a graph model. Neither is equivalent to the geometry-dependent matrix rank. The contrast also depends on the selection threshold: at $C_{{\rm net},i}\geq5$, $C_{\rm net}$-neighbor clusters in rolling-friction cases percolate over a wider sampled gap range than in sliding-only cases. In arrested snapshots, both diagnostics percolate in most frictional cases, but PG rigid clusters do not percolate for $(1,0)$ or frictionless disks (\cref{f:arrested_clusters}). Each arrested point is a single snapshot. Particlewise constraint counts, graph rigidity, and percolation are therefore distinct measurements, not interchangeable tests of arrest.

Comparison with earlier work requires attention to both the particles and the cluster definition. \citet{pandare2026contact} found strong rigid-cluster growth closer to the rheological jamming reference for stiffer particles than in the softer-particle simulations of \citet{santra2025rigid}. Our small sliding-only PG memberships and lack of percolation on the flowing branch are consistent with growth occurring beyond the sampled range. The arrested snapshots differ between sliding coefficients, however, and we do not vary stiffness; these observations do not establish stiffness as the cause or require a rigidity transition to coincide with jamming in the hard-particle limit. The interpretation does not apply to the large frictionless PG membership, which includes rigid pairs. Unlike some earlier analyses, we retain cluster particles that touch nonrigid neighbors. Removing them selects an interior subset and can change percolation; retaining them does not make the clusters isolated load-bearing bodies.

The present comparison is not exhaustive. $k$-cores require contacts within the same subgraph \citep{sedes2022core}, while third-order loops have been related to viscosity \citep{damico2025loops}; neither is tested here as a predictor of arrest. In three dimensions, the counting characterization used for two-dimensional rigidity is not a general exact test for arbitrary contact networks \citep{chubynsky2007}. The geometry-dependent constraint matrix can nevertheless be constructed, and its null space can probe relative motions within proposed clusters. The relation between three-dimensional $C_{\rm net}$-neighbor clusters and rigidity remains untested.

Our central result is that constraint independence provides a common quantitative perspective across friction cases while exposing differences that a common benchmark cannot capture. Rolling friction changes not only how many constraints are redundant, but also the fraction of particles carrying contacts and how clusters percolate. Connecting these structures to stress support and arrest calls for geometry- and force-sensitive analyses and better arrested-state statistics. The spatial organization of rigidity near shear jamming remains open.

\section*{Data availability}

The data and analysis code supporting this study are available from the authors upon reasonable request.

\appendix

\begin{figure*}[!t]
    \centering
    \includegraphics[width=\linewidth]{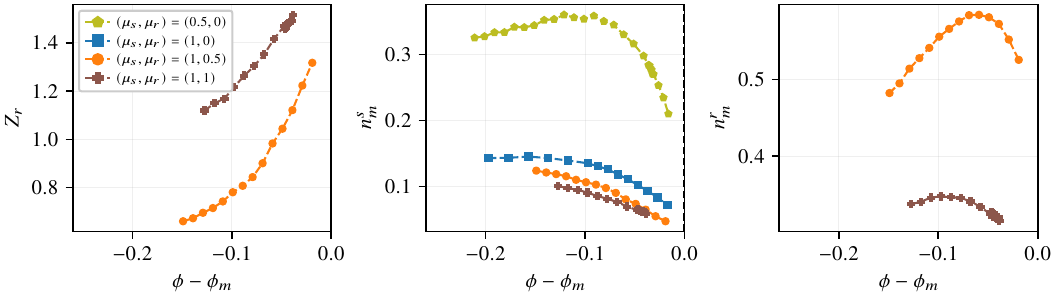}
    \caption{Contact states versus $\Delta\phi$ on the flowing branch. Left: contacts stuck in rolling $Z_r$, counting both contact incidences. Middle and right: mobilized sliding and rolling contacts per contact-bearing particle, $n_m^s$ and $n_m^r$, counting each contact once. These are counts per contact-bearing particle, not fractions of contacts. For $n_m^r$, sliding is stuck and rolling is mobilized.}
    \label{f:contact_states}
\end{figure*}

\section{Constraint matrix and rank}\label[appendix]{app:rank}

For disks, let $\mathbf u_i$ and $\theta_i$ be infinitesimal translations and rotations, $w_i=a_i\theta_i$, and $\mathbf t_{ij}=\hat{\mathbf z}\times\mathbf n_{ij}$. The normal, sticking-sliding, and sticking-rolling rows of $\mathsf R$ impose
\begin{align}
    \mathbf n_{ij}\cdot(\mathbf u_j-\mathbf u_i)&=0\ ,\\
    \mathbf t_{ij}\cdot(\mathbf u_j-\mathbf u_i)-(w_i+w_j)&=0\ ,\\
    \frac{a_jw_i-a_iw_j}{a_i+a_j}&=0\ .
\end{align}
The latter two rows are included only when the corresponding contact motion is stuck. Rotational columns are omitted for frictionless disks. The roughness gap is neglected in the rotational lever arms, and the instantaneous periodic cell is fixed.

Each nonzero row is normalized to unit Euclidean norm before numerical rank estimation. We use dense or sparse methods and, when necessary, leaf-contact elimination, which iteratively removes particles incident to only one active contact. Singular values smaller than $\tau$ times the largest singular value are treated as zero, with $\tau=\max[10^4\max(M,D)\epsilon_{\rm mach},10^{-8}]$.

Rank--nullity gives $N_0=D-r$ unconstrained infinitesimal motions and $N_{\rm ss}=M-r$ row dependencies, so $N_0-N_{\rm ss}=D-M$ \citep{pellegrino1986matrix}. In the associated bilateral-constraint problem, $N_{\rm ss}$ counts algebraic states of self stress; these need not satisfy the unilateral normal-force and friction inequalities. The two uniform translations satisfy every row in the fixed periodic cell, giving $C_{\rm ind}\leq2d_f-4/N_a$. Other zero modes may also be present. The correction $4/N_a$ is at most about $0.003$ for our systems and is neglected in the nominal benchmark.

\section{Fit parameters and contact states}\label[appendix]{app:states}

\cref{tab:mp_fit_params} reports the Maron--Pierce fit parameters and the sampled flowing and arrested packing fractions. The fitted $\phi_m$ is a rheological reference, not a directly measured arrest threshold.

\begin{table}[!t]
    \centering
    \begin{tabular}{c c c c c}
    \hline
    $(\mu_s,\mu_r)$ & $\phi_m$ & $\alpha$ & $\phi_{\rm flow}$ & $\phi_{\rm arr}$\\
    \hline
    $(0,0)$   & $0.8465\pm0.0008$ & $0.36\pm0.02$ & $0.824$ & $0.825$\\
    $(0.5,0)$ & $0.8111\pm0.0007$ & $1.03\pm0.04$ & $0.795$ & $0.800$\\
    $(1,0)$   & $0.7971\pm0.0004$ & $1.38\pm0.03$ & $0.780$ & $0.790$\\
    $(1,0.5)$ & $0.7491\pm0.0014$ & $2.08\pm0.12$ & $0.730$ & $0.738$\\
    $(1,1)$   & $0.7275\pm0.0016$ & $4.10\pm0.23$ & $0.689$ & $0.690$\\
    \hline
    \end{tabular}
    \caption{Maron--Pierce fit parameters at $\tilde\sigma=100$. Uncertainties are one standard error of the fit, not uncertainties on an arrest threshold. $\phi_{\rm flow}$ and $\phi_{\rm arr}$ are the largest sampled flowing and smallest sampled arrested packing fractions.}
    \label{tab:mp_fit_params}
\end{table}

\cref{f:contact_states} shows contacts stuck in rolling and the mobilized-contact counts. Near the dense end of each frictional flowing branch, most contacts are stuck in sliding, while the number of sliding-mobilized contacts per contact-bearing particle decreases. With rolling friction, contacts stuck in rolling contribute $Z_r$ to $C_{\rm net}$, but rolling-mobilized contacts remain present even in the densest sampled states. The latter are counted by $n_m^r$, a number per contact-bearing particle, not a fraction of contacts. Contact states set the raw count; the matrix rank determines constraint independence.

\section{Arrested cluster diagnostics}\label[appendix]{app:arrested}

\begin{figure*}[!t]
    \centering
    \includegraphics[width=\linewidth]{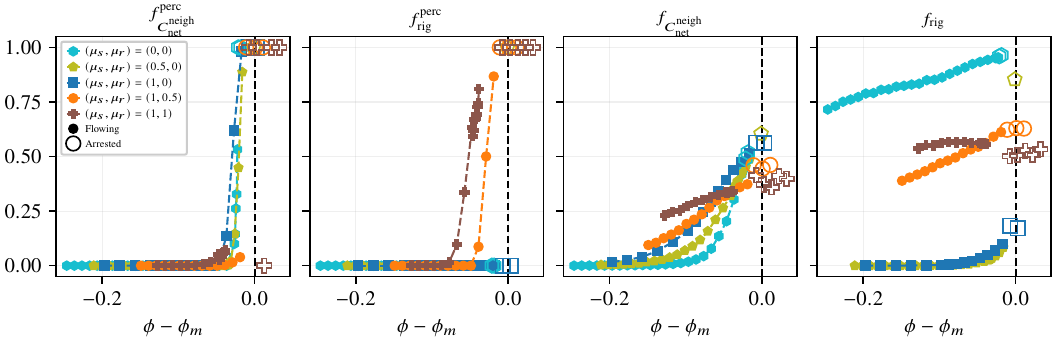}
    \caption{Cluster diagnostics versus $\Delta\phi=\phi-\phi_m$. From left to right: percolation of $C_{\rm net}$-neighbor clusters at $C_{{\rm net},i}\geq2d_f$, percolation of PG rigid clusters, and the corresponding fractions of all particles belonging to each cluster type. Solid symbols are flowing strain averages; hollow symbols are individual arrested snapshots, for which percolation is either $1$ or $0$. The vertical dashed lines mark $\Delta\phi=0$.}
    \label{f:arrested_clusters}
\end{figure*}

\cref{f:arrested_clusters} compares the cluster diagnostics for flowing and arrested states. Each arrested point is a single snapshot recorded within the output interval $\Delta\gamma=0.01$, not a strain average. Some points lie at $\Delta\phi<0$, since arrest in a finite system can occur below the extrapolated $\phi_m$.

\begin{figure*}[!t]
    \centering
    \includegraphics[width=\linewidth]{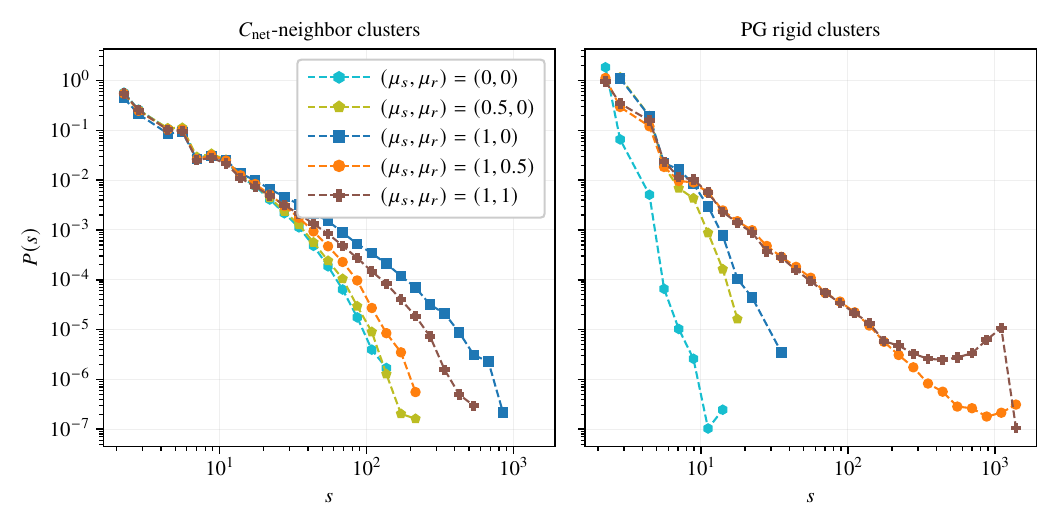}
    \caption{Probability density $P(s)$ of cluster size $s$ at $\phi_m-\phi\simeq0.04$, for $C_{\rm net}$-neighbor clusters (left) and PG rigid clusters (right). For each friction case the sampled $\phi$ closest to this gap is used, and cluster sizes are pooled over sampled strains $\gamma\geq2$. Bins are logarithmically spaced, and counts are normalized by bin width and total cluster count.}
    \label{f:cluster_size}
\end{figure*}

$C_{\rm net}$-neighbor clusters percolate in all arrested snapshots except one $(1,1)$ snapshot at $\phi=0.74$; PG rigid clusters percolate for $(0.5,0)$, $(1,0.5)$, and $(1,1)$, but not for $(1,0)$ or $(0,0)$. Their membership also differs between the sliding-only cases: about $18\%$ of particles belong to PG rigid clusters in the $(1,0)$ arrested snapshots, compared with about $85\%$ for $(0.5,0)$ and $50$--$63\%$ with rolling friction. More snapshots and independent runs are needed to establish these observations.

\section{Cluster-size distributions}\label[appendix]{app:clusters}

\cref{f:cluster_size} shows cluster-size distributions at $\phi_m-\phi\simeq0.04$, the gap of the snapshots in \cref{f:percolation_map}. The $C_{\rm net}$-neighbor distributions differ mainly in their tails, which are longest for $(1,0)$. For PG rigid clusters, the frictionless distribution contains mostly pairs and small groups; clusters in the sliding-only cases also remain small. The rolling cases have broader distributions, and for $(1,1)$ an upturn near $s\sim10^3$ reflects system-spanning clusters.

\bibliography{ref}

\end{document}